\documentclass[acmsmall,nonacm]{acmart}
\AtBeginDocument{%
  }

\usepackage{algorithm}
\usepackage{algpseudocode}
\usepackage{tikz}
\usepackage{booktabs}
\usepackage{multirow}
\usepackage{makecell}
\usepackage{graphicx}
\usepackage{etoolbox}
\usepackage{enumitem}

\newcommand{\compactsize}{\normalsize}
\newcommand{\proofpar}[1]{\par\smallskip\noindent\emph{#1.}\ }

\AtEndPreamble{%
\theoremstyle{acmdefinition}

\theoremstyle{acmplain}
\newtheorem{fact}[theorem]{Fact}
}

\newcommand{\costfig}{figure}
\newcommand{\costwidth}{\columnwidth}
\makeatletter
\newcommand{\tightthm}{\thm@preskip=2pt plus 1pt\thm@postskip=2pt plus 1pt}
\makeatother
\newcommand{\OptA}{Guaranteed Recovery}
\newcommand{\OptB}{Recovery with Fallback}
\begin{document}

\title[Reducing the Latency and Communication of Fault Tolerant Fast Matrix Multiplication]{Reducing the Latency and Communication of Fault Tolerant
Fast Matrix Multiplication Algorithms}

\author{Yuval Spiizer}
\email{yuval.lahav@mail.huji.ac.il}
\affiliation{%
  \institution{Tel Aviv University}
  \city{Tel Aviv}
  \country{Israel}}

\renewcommand{\shortauthors}{Spiizer}

\begin{abstract}
Hardware faults grow more likely as distributed computations scale,
making fault tolerance essential. Matrix multiplication is a
fundamental computational kernel across scientific computing and
machine learning. We measure a fault tolerant algorithm's cost as its
overhead over a fault-free algorithm with $P$ processors, $BW$
communication, and latency $L$, when protecting against $f$
faults in total. Birnbaum et al. gave the
first fault-tolerant Strassen algorithm, trading additional
processors against latency, and using recomputation for the
point-wise multiplication phase.

We give a fault tolerant Strassen algorithm with lower latency and
communication. For adversarial faults, our algorithm includes no recomputations.
Compared to Birnbaum et al., at their own best case for
latency, we reduce the latency from $O(fL+f)$ to $O(L+f)$, the
communication cost from $BW\cdot O(f)$ to $BW\cdot O(1+fP^{-0.2876})$, and
the additional processors from $\sqrt P\cdot f$ to about $fP^{0.3562}+f$.
We achieve this via two techniques:
a weighted checksum with deferred symbolic recovery for the
point-wise multiplication phase and the decoding phase, and a generalized
linear code, applied once rather than at every level of the
recursion, for the encoding phase.
A single fault needs no recomputation. For $f>1$ faults we give two variants
that differ only in the checksum weights: Guaranteed Recovery, for adversarial
faults, never recomputes, and Recovery with Fallback, for random faults,
recomputes only on a rare unrecoverable pattern and never returns a wrong result.

\end{abstract}



\maketitle

\section{Introduction}
\label{sec:introduction}

Large distributed machines are exposed to hardware faults. As
systems grow toward exascale, the mean
time between failures shortens correspondingly. A computation
spanning many thousands of processors over a long run must expect
faults \emph{during}, not just between, its
executions~\cite{Cappello2009,CappelloEtAl2014}. Faults are broadly
classified by a standard taxonomy~\cite{AvizienisEtAl2004} into three
kinds. A \emph{soft} fault is silent: a processor returns an incorrect
value with no indication anything went wrong. A \emph{hard}
(fail-stop) fault stops a processor responding entirely, and its data
is lost. A \emph{delay} fault slows a processor down without losing anything,
and is handled by load balancing or replication~\cite{NissimSchwartz2023}, or
treated as a hard fault. This paper addresses hard faults, following the same model as
the line of work it builds
on~\cite{HuangAbraham1984,JouAbraham1984,JouAbraham1988,GunnelsEtAl2001,ChenDongarra2006,ChenDongarra2008,BouteillerEtAl2015,BosilcaEtAl2009,NguyenWeissburgJeong2023,BirnbaumSchwartz2018,BirnbaumNissimSchwartz2020,NissimSchwartzSpiizer2024,NissimSchwartzSpiizer2025}.

Matrix multiplication is a fundamental kernel of scientific
computing~\cite{GolubVanLoan2013,TrefethenBau1997,Saad2003,Demmel1997,Higham2002}, machine
learning~\cite{GoodfellowEtAl2016,LeCunEtAl1998,VaswaniEtAl2017,Krizhevsky2012,HeEtAl2016}, and graph
algorithms~\cite{CormenEtAl2009,KepnerGilbert2011,Seidel1995,AlonGalilMargalit1997,Zwick2002}.
Since Strassen's discovery~\cite{Strassen1969}, \emph{fast} algorithms
have offered real speedups at scale: Strassen's algorithm uses $O(n^{2.807})$
operations instead of $O(n^3)$, and has a communication-optimal
parallelization, CAPS~\cite{BallardEtAl2012}, on which this paper builds.
Other fast algorithms~\cite{Pan1980,HuangPan1998,LeGall2012,LeGallUrrutia2018}
benefit most when parallelized communication-optimally across many
processors~\cite{BallardEtAl2012,DemmelEtAl2013}.

Fast algorithms carry a numerical cost, which is part of why they are
not yet as common in practice as classical multiplication. Their
element-wise error bounds are worse than the classical algorithm's.
Bini and Lotti~\cite{BiniLotti1980} first analyzed this cost. Demmel et al.~\cite{DemmelDumitriuHoltzKleinberg2007}
later showed that a broad class of fast algorithms, Strassen's
included, is still stable in a weaker, normwise sense. This weaker
guarantee is usually acceptable in practice. But it is one reason,
together with a large leading constant and implementation complexity,
that fast algorithms only outperform classical ones on sufficiently
large matrices, and see limited use otherwise.
Algorithms that include interpolation pay a numerical cost for its
divisions by small primes, and many works aimed to
lower their number~\cite{Bodrato2007,BodratoZanoni2007,Zanoni2009,Zanoni2010,NissimSchwartzSpiizer2025acda,NissimSchwartzSpiizer2026}.
We also use interpolation, to recover lost values, which adds a numerical cost.

Faults also differ in how they are distributed. In the
\emph{random} fault model, faults strike processors independently of the
algorithm, according to a stochastic process. The checkpoint-restart
literature models them as Poisson~\cite{Daly2006}, and field studies of
supercomputers fit time between failures well by a Weibull
distribution~\cite{SchroederGibson2010}. Costs are then measured in
expectation, and an algorithm may fail on a small fraction of fault
patterns, provided the failure is detected and the computation repeated.
In the \emph{adversarial} fault model, at most $f$ faults are placed by
an adversary who knows the algorithm, and the guarantee must hold for every
pattern. This is the worst-case viewpoint of the Byzantine generals
problem~\cite{LamportShostakPease1982} and of coded computing against malicious
workers~\cite{YuEtAl2019}. It also generalizes to a Byzantine adversary, which controls at most
$f/2$ processors and may change their values arbitrarily: in coded
computation, tolerating an arbitrary error costs twice the redundancy of
tolerating an erasure~\cite{YuEtAl2019}. We state our results for $f$
fail-stop faults.

Generic solutions exist~\cite{Cappello2009,CappelloEtAl2014,AvizienisEtAl2004},
but are costly at scale. Checkpoint-restart saves the state to stable
storage or to other processors' memory~\cite{PlankLiPuening1998,ElnozahyEtAl2002},
at substantial I/O or communication cost, and ignores the structure of the
computation. Replication~\cite{FerreiraEtAl2011} at least doubles the
resources. \emph{Algorithm-based fault tolerance} (ABFT) instead exploits the
algebraic structure of the computation, and is the approach we follow.
Fast matrix multiplication is thus a natural target for ABFT, since it
is run at the scale where faults are expected.

\subsection{Previous Work}
\label{sec:previous}

\begin{table*}[!t]
\centering
\caption{Resource overhead against $f$ faults over the run, in the unlimited
memory and limited memory cases.}
\label{tab:comparison}
\resizebox{\textwidth}{!}{
\renewcommand{\arraystretch}{1.5}
\begin{tabular}{|l|l|l|l|l|l|}
\hline
Algorithm & $F'$ (flops) & $BW'$ (bandwidth) & $L'$ (latency) & Additional processors & Fault model \\
\hline
\multicolumn{6}{|c|}{\textbf{Unlimited memory:} $M=\Omega(n^2/P^{2/\omega_0})$}\\
\hline
\makecell[l]{CAPS~\cite{BallardEtAl2012,McCollTiskin1999,LipshitzEtAl2012}\\(not fault tolerant)} &
$F=O(n^{\omega_0}/P)$ & $BW=O(n^2/P^{2/\omega_0})$ & $L=O(\log P)$ & $-$ & none \\
\hline
\makecell[l]{Processors minimizing\\($d=\log_7P$)~\cite{BirnbaumNissimSchwartz2020}} &
\multirow{3}{*}{$F\cdot(1+o(f))$} & \multirow{3}{*}{$BW\cdot O(f)$} &
$L\cdot O(\log P+f)$ & $7f$ & \multirow{3}{*}{adversarial} \\
\cline{1-1}\cline{4-5}
\makecell[l]{Communication minimizing\\($d=2$)~\cite{BirnbaumNissimSchwartz2020}} & & & $O(f\cdot L+f)$ & $\sqrt P\cdot f$ & \\
\cline{1-1}\cline{4-5}
General case~\cite{BirnbaumNissimSchwartz2020} & & & $O((d+f)\cdot L+d\cdot f)$ & $P^{1/d}\cdot f$ & \\
\hline
This paper &
$F+f\cdot o(F)$ & $BW\cdot O(1+fP^{-0.2876})$ & $O(L+f)$ & $f\cdot P^{0.3562}+f$ & adversarial and random \\
\hline
\hline
\multicolumn{6}{|c|}{\textbf{Limited memory:} $M=O(n^2/P^{2/\omega_0})$}\\
\hline
\makecell[l]{CAPS~\cite{BallardEtAl2012,McCollTiskin1999,LipshitzEtAl2012}\\(not fault tolerant)} &
$F=O(n^{\omega_0}/P)$ & $BW=O\bigl(n^{\omega_0}/(P M^{\omega_0/2-1})\bigr)$ &
$L=O\bigl(n^{\omega_0}/(PM^{\omega_0/2})\cdot\log P\bigr)$ & $-$ & none \\
\hline
\makecell[l]{Processors minimizing\\($d=\log_7P$)~\cite{BirnbaumNissimSchwartz2020}} &
\multirow{3}{*}{$O\bigl(F\cdot(1+\frac{f}{M^{\omega_0/2-1}})+f\cdot M\bigr)$} &
\multirow{3}{*}{$O(f\cdot BW+f\cdot M)$} &
$O\bigl(L\cdot(\log P+f)+f\log P\bigr)$ & $7f$ & \multirow{3}{*}{adversarial} \\
\cline{1-1}\cline{4-5}
\makecell[l]{Communication minimizing\\($d=2$)~\cite{BirnbaumNissimSchwartz2020}} & & & $O\bigl(L\cdot(1+\frac{f}{\log P})+f\log P\bigr)$ & $\sqrt P\cdot f$ & \\
\cline{1-1}\cline{4-5}
General case~\cite{BirnbaumNissimSchwartz2020} & & & $O\bigl(L\cdot(1+\frac{f}{\log P})\cdot d+f\log P\bigr)$ & $P^{1/d}\cdot f$ & \\
\hline
This paper &
$F+BW\cdot O(fP^{-0.2876})$ & $BW\cdot O(1+fP^{-0.2876})$ & $O\bigl(L\cdot(1+\frac{f}{\log P})\bigr)$ & $fP^{0.3562}+f$ & adversarial and random \\
\hline
\end{tabular}
}

\smallskip
\footnotesize
Here $f$ is the total number of faults over the run, $n$ the matrix
dimension, $P$ the number of processors, $\omega_0=\log_2 7\approx2.807$,
and $M$ the per-processor memory. The first three algorithm rows of each block are Birnbaum et
al.'s~\cite{BirnbaumNissimSchwartz2020} full tradeoff family, parametrized
by $2\le d\le\log_7P$, for adversarial faults. The row for this paper is
suitable for both fault models, with only a difference in the coefficients,
plus a rare recomputation in the random model
(Section~\ref{sec:multiple}). In the limited memory case, $R=\bigl(n/(\sqrt
M\,P^{0.3562})\bigr)^{\omega_0}$ is the number of DFS leaves
(Section~\ref{sec:lm}), for switch-point size $\sqrt M\,P^{0.3562}$.
\end{table*}

\begin{table*}[t]
\centering
\caption{Unrecoverable fraction and coefficient size of the two variants for $f=2$ faults.}
\label{tab:options}
\small
\renewcommand{\arraystretch}{1.1}
\begin{tabular*}{\textwidth}{@{\extracolsep{\fill}}llccccc@{}}
\toprule
Variant and weights & & $n_0=4$ & $n_0=16$ & $n_0=64$ & $n_0=256$ & $n_0=1024$\\
\midrule
\multicolumn{7}{@{}l}{\textbf{\OptA{}} (adversarial), two-variable weights}\\
\quad points $(2,6),(4,2)$ & failures & $0$ & $0$ & $0$ & $0$ & $0$\\
 & bits & $11$ & $54$ & $226$ & $914$ & $3667$\\
\midrule
\multicolumn{7}{@{}l}{\textbf{\OptB{}} (random), single-variable weights}\\
\quad weights $(2,4)$ & failures & $1.1\cdot10^{-2}$ & $6.5\cdot10^{-4}$ & $2.6\cdot10^{-5}$ & $8.7\cdot10^{-7}$ & $2.8\cdot10^{-8}$\\
 & bits & $12$ & $60$ & $252$ & $1020$ & $4092$\\
\quad weights $(2,3)$ & failures & $2.6\cdot10^{-2}$ & $1.4\cdot10^{-3}$ & $5.1\cdot10^{-5}$ & $1.7\cdot10^{-6}$ & $5.5\cdot10^{-8}$\\
 & bits & $10$ & $48$ & $200$ & $808$ & $3243$\\
\bottomrule
\end{tabular*}

\raggedright\noindent Here \emph{failures} is the fraction of sets of two lost items that cannot be
recovered, with both checksums alive and the lost items ranging over all
products and output blocks, and \emph{bits} is the base-2 logarithm of the largest
coefficient, rounded. Failures are counted exactly (Section~\ref{sec:optA}), and for
$n_0\le16$ they coincide with an exhaustive test of every pair.
\end{table*}

\begin{\costfig}[t]
\centering
\includegraphics[width=\costwidth,trim=0 4 0 0,clip]{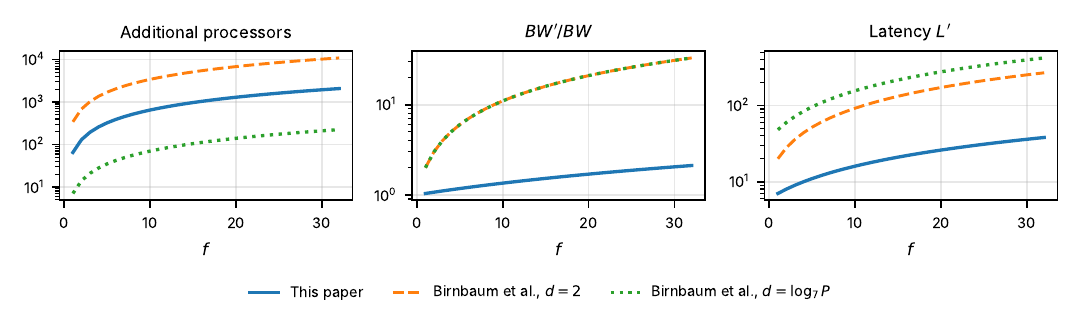}
\caption{Unlimited-memory overhead against the number of faults $f$,
at $P=7^6$: this paper and Birnbaum et
al.~\cite{BirnbaumNissimSchwartz2020} at $d=2$ and $d=\log_7P$. The
curves are the unlimited-memory bounds of Table~\ref{tab:comparison} with all
$O(\cdot)$ constants set to $1$, so they show the shape of the
asymptotics, not measured costs. At $d=\log_7P$ Birnbaum et al.\ use
fewer additional processors than we do.}
\Description{Three line charts against the number of faults f on logarithmic vertical axes: additional processors, the communication ratio, and latency. The curve for this paper is lowest for communication and latency; for additional processors it lies below the Birnbaum et al. curve for d equals 2 and above the one for d equals log base 7 of P.}
\label{fig:costs}
\end{\costfig}

Unless noted otherwise, the ABFT work below is adversarial: it recovers
from any bounded number of faults, wherever they strike. Checkpoint-restart
is analyzed in the random model~\cite{Daly2006}.

ABFT originates with Huang and Abraham~\cite{HuangAbraham1984}, who
append a checksum row and column to the operands of a classical matrix
multiplication, so that the product carries consistent checksums. A
single fault, at any position, can be detected, and with a second checksum
located and corrected (adversarial, $f=1$). Jou and
Abraham~\cite{JouAbraham1984} generalized this to weighted checksums, so that
multiple simultaneous faults stay distinguishable (adversarial). This is the
same idea of weighted linear combinations fixed in advance that underlies the
linear-code protection of Section~\ref{sec:bfsdfs}. Later work covers FFT networks~\cite{JouAbraham1988}, roll-back
correction~\cite{GunnelsEtAl2001}, checkpoint-free and fail-stop
recovery~\cite{ChenDongarra2006,ChenDongarra2008}, dense factorizations
under multiple failures~\cite{BouteillerEtAl2015}, high-performance
computing~\cite{BosilcaEtAl2009} and coded QR
decomposition~\cite{NguyenWeissburgJeong2023}, all adversarial.

For \emph{fast} matrix multiplication, Ballard et al.~\cite{BallardEtAl2012} gave
the communication-optimal BFS-DFS parallelization of Strassen's algorithm, with
$BW=O(n^2/P^{2/\omega_0})$ and $L=O(\log P)$, where $\omega_0=\log_2 7$; see also
\cite{McCollTiskin1999,LipshitzEtAl2012}. It is not fault tolerant. Birnbaum and
Schwartz~\cite{BirnbaumSchwartz2018} first adapted ABFT to classical and 2.5D
matrix multiplication. Birnbaum et al.~\cite{BirnbaumNissimSchwartz2020} then gave
the first fault-tolerant BFS-DFS Strassen algorithm, with, for a tradeoff
parameter $2\le d\le\log_7P$, arithmetic cost $F\cdot(1+o(f))$, communication
$BW\cdot O(f)$, latency $O((d+f)L+df)$ and $P^{1/d}\cdot f$ additional
processors, where $f$ is the total number of faults over the run, placed
adversarially. They protect the additive (encoding and decoding) phases with a
linear code recreated through the BFS recursion, but for the point-wise
multiplication phase they fall back to \emph{recomputation}: the lost data is
recomputed from scratch once the recursion completes, at the price of long
latency and extra communication.
G\"uney and Arslan~\cite{GuneyArslan2022} run two distinct Strassen-like
algorithms instead of replicating one, which creates new check relations and
needs fewer compute nodes than replication. Their model is random, and they bound the
probability that the product cannot be reconstructed.

Fault tolerance for Toom-Cook algorithms, the integer-multiplication analogue,
has developed in parallel. Nissim et
al.~\cite{NissimSchwartzSpiizer2024} gave the first fault-tolerant parallel
Toom-Cook algorithm. Nissim et al.~\cite{NissimSchwartzSpiizer2025} then reduced
its processor overhead with a systematic generator-matrix technique, which
eliminates recomputation for the phases it protects. We generalize it for the
encoding phase (Section~\ref{sec:bfsdfs}). Both follow the adversarial model.

\subsection{Our Contribution}
\label{sec:contribution}

We provide a fault tolerant fast matrix multiplication algorithm with lower
latency and lower communication than previous work, protecting the
point-wise multiplication phase, encoding and decoding against $f$ faults
over the run (Section~\ref{sec:overhead}). For adversarial faults, our
algorithm includes no recomputations. Compared to Birnbaum et
al.'s~\cite{BirnbaumNissimSchwartz2020} communication-minimizing
algorithm ($d=2$), we reduce every overhead cost
(Table~\ref{tab:comparison} and Figure~\ref{fig:costs}). In the unlimited
memory case the communication drops from $BW\cdot O(f)$ to
$BW\cdot O(1+fP^{-0.2876})$ (where $P^{2\log_7 2-1}=P^{-0.2876}$), the
latency from $O(fL+f)$ to $O(L+f)$, the arithmetic from $F\cdot(1+o(f))$
to $F+f\cdot o(F)$, and the additional processors from $\sqrt P\cdot f$ to
$fP^{0.3562}+f$ (where $P^{\log_7 2}=P^{0.3562}$). In the limited memory
case the communication drops from $O(f\cdot BW+f\cdot M)$ to
$BW\cdot O(1+fP^{-0.2876})$, the latency from
$O\bigl(L\cdot(1+\frac{f}{\log P})+f\log P\bigr)$ to
$O\bigl(L\cdot(1+\frac{f}{\log P})\bigr)$, the arithmetic from
$O\bigl(F\cdot(1+\frac{f}{M^{\omega_0/2-1}})+f\cdot M\bigr)$ to
$F+BW\cdot O(fP^{-0.2876})$, and the additional processors as above. At their
other extreme, $d=\log_7P$, Birnbaum et al.\ use fewer additional processors
but pay more latency and communication. Although we present the construction
for Strassen's algorithm, it generalizes trivially to every other fast matrix
multiplication algorithm (Appendix~\ref{sec:other}).

Our results for each fault model are as follows.
\begin{itemize}[leftmargin=*,nosep]
\item \emph{Single fault.} The two models coincide, and one fixed weight,
$w=2$, always suffices over the integers (Section~\ref{sec:algorithm}).
\item \emph{More than one fault.} For $f>1$ we give two variants of the same
construction, which differ only in the checksum weights
(Section~\ref{sec:multiple}). Table~\ref{tab:options} compares them by the
fraction of unrecoverable fault patterns and the bit size of the
coefficients, for $n_0$ from $4$ to $2^{10}$.
\item \emph{\OptA{}} targets the adversarial model. It uses two-variable
weights and recovers from every pattern of at most $f$ faults, with no
recomputation and no failure probability (Theorem~\ref{thm:multi}). By the generalization in the fault model
discussion above it extends to a Byzantine adversary controlling $f/2$
processors. Its explicit integer points, certified
for $f=2$ up to $n_0=1024$, have about $3.6\,n_0$ bits.
\item \emph{\OptB{}} targets the random model. It keeps the small
single-variable weights of the single-fault case, which are explicit and need
no certification, and recovers from almost every pattern. The rare
unrecoverable pattern is detected locally, before any recovered value is used,
and costs a recomputation (Theorem~\ref{thm:optB}), so it never returns a wrong
answer. For $f=2$ the unrecoverable fraction is $1.1\%$ at $n_0=4$ and falls by
a factor of about $30$ with every factor $4$ in $n_0$, to $3\cdot10^{-8}$ at
$n_0=1024$. Its coefficients are smaller than \OptA{}'s by only about $12\%$ of
the bits, for the weights $(2,3)$.
\end{itemize}

These improvements come from two distinct ideas: one for the
point-wise phase, reused for decoding, and one for encoding.

For the point-wise multiplication phase, we cannot use a linear code
directly. A lost product is not a linear function of the surviving
data, not at the moment of loss. Instead, we let the lost value
propagate \emph{symbolically}, as an indeterminate, through the rest
of the computation. The final output becomes an affine function of a
single unknown scalar. A weighted checksum, computed alongside the
main recursion, then pins down this scalar once the recursion
completes. It is structurally similar to Jou and Abraham's weighted
checksums~\cite{JouAbraham1984}, but built from Strassen's own
decoding coefficients. This deferred, symbolic recovery is what
avoids recomputing the lost product. A single weighted checksum, computed once,
protects an entire recursive computation, not one flat matrix
operation. Moreover, we show that a single, fixed weight $w=2$
always suffices for this checksum over the integers, at any recursion depth
(Proposition~\ref{prop:weight2}), which eliminates the need for any
runtime weight-searching procedure. For $f>1$ faults we use $f$
checksums and recover the total correction to the output rather than
each lost value, with two options for the weights. \OptA{} uses
two-variable weights and is correct for every fault pattern, even an
adversarial one (Theorem~\ref{thm:multi}). \OptB{} keeps the small
single-variable weights, recovers from almost all random fault
patterns, detects the rare unrecoverable one, and recomputes
(Theorem~\ref{thm:optB}). The recovery (Algorithm~\ref{alg:multi}) is a linear
process that is essentially an interpolation, and thus carries a numerical
cost, as in Birnbaum et al.~\cite{BirnbaumNissimSchwartz2020} and Nissim et
al.~\cite{NissimSchwartzSpiizer2024,NissimSchwartzSpiizer2025}.

For encoding, we replace Birnbaum et al.'s per-level linear code
with a generalization of the systematic generator-matrix technique of
Nissim et al.~\cite{NissimSchwartzSpiizer2025}. They developed it for
fault-tolerant Toom-Cook algorithms, for one specific linear
operation. We state and use their technique for an arbitrary linear
operation $U$ (Section~\ref{sec:bfsdfs}). We then apply it directly to
Strassen's own encoding matrices $U_0,V_0$, which already represent
the \emph{entire} encoding computation, across all $l_{\mathrm{BFS}}$
BFS levels at once, a consequence of the same recursive composition
that lets us treat the whole BFS phase as a single flat bilinear
algorithm (Section~\ref{sec:strassen}). Protecting them costs two
one-time all-reduce operations, not one recreated at every level.

For decoding, the same checksum construction that protects the
point-wise phase applies directly, at no extra machinery: a lost
block of the decoded output is replaced by a fresh indeterminate,
exactly as for a lost product, and the same weighted-checksum
recovery applies unchanged. This is exactly where the $d$-dependent
latency of prior work disappears.

\subsection{Paper Organization}
\label{sec:organization}

Section~\ref{sec:prelim} fixes notation. It recalls the computational
and fault model, bilinear algorithms, Strassen's algorithm, and the
BFS-DFS parallelization, together with the linear-code protection
technique we build on. Section~\ref{sec:algorithm} gives our
construction for a single fault: the weighted checksum, the symbolic
response to a fault, recovery, and its correctness, including a proof
that the fixed weight $w=2$ always suffices. Section~\ref{sec:multiple}
generalizes this to $f>1$ simultaneous faults, in two options,
\OptA{} and \OptB{}. Section~\ref{sec:overhead}
analyzes the resulting overhead, in both the unlimited and limited
memory regimes, and combines it with the linear-code protection of
encoding into a single resource bound.
Section~\ref{sec:discussion} discusses what more can be done, and
what remains open.

\section{Preliminaries}
\label{sec:prelim}

Next, we fix notation and recall the background this paper builds on:
the computational and fault model, bilinear
algorithms, Strassen's algorithm, and its BFS-DFS parallelization.

\subsection{Notation}
\label{sec:notation}
\vspace{-3pt}

Next, we fix the notation used throughout the paper. Throughout, $R$ denotes a commutative ring with unity.
All arithmetic is exact: $R$ is the ring of integers, or a large finite
field, and the construction is not designed for floating-point
arithmetic, where fast algorithms are already less accurate than the
classical one (Section~\ref{sec:discussion}).

For $A\in R^{n\times m}$, we write $\vec A\in R^{nm}$ for its
vectorization, and $A_{i,j}$ for the entry in row $i$, column $j$,
viewed as a coordinate of $\vec A$ indexed by the pair $(i,j)$.

For vectors $u\in R^p$ and $v\in R^q$, the \emph{tensor product}
$u\otimes v$ is the vector in $R^{p}\otimes R^{q}$ (identified
throughout with $R^{pq}$) whose entry at index $(i,j)$ is $u_iv_j$; a
tensor of this form is called \emph{rank-1} (or \emph{simple}). A
general tensor $T\in R^p\otimes R^q\otimes R^s$ is a finite sum of
simple tensors; the \emph{rank} of $T$ is the smallest number of simple
tensors summing to it.

\vspace{-3pt}\paragraph{Exceptional sets} Our theorems choose weights that avoid a finite
``exceptional'' set. We use the standard fact that a nonzero polynomial over an
infinite integral domain has a non-root, by the Schwartz-Zippel
lemma~\cite{Schwartz1980,Zippel1979} (see~\cite{CoxLittleOShea2015} for varieties). Hence the
union of the zero sets of finitely many nonzero polynomials, one per fault
pattern, is a proper subset, and weights outside it exist.

\subsection{Computational and Fault Model}
\label{sec:model}
\vspace{-3pt}

Next, we describe the computational and fault model we use
throughout. We use the standard distributed-memory, peer-to-peer computational and
fault model \cite{BallardEtAl2012,BirnbaumNissimSchwartz2020}. A
parallel machine consists of $P$ processors, each with a local memory
of $M$ words, communicating via point-to-point message passing: sending
a message of $w$ words costs $\alpha+\beta w$ for machine-dependent
constants $\alpha,\beta$, independent of sender or receiver identity.
Local arithmetic operations cost $\gamma$ each. For an algorithm, $F$,
$BW$, $L$ denote the number of arithmetic operations, words
communicated, and messages sent along the critical path, with total
running time modeled as $\gamma F+\beta\,BW+\alpha L$. Given resources
$(P,M,F,BW,L)$ for a fault-free algorithm, we write
$(P',M',F',BW',L')$ for a fault-tolerant adaptation of it. We analyze
$M'$ separately, once the mechanism that requires it is in place
(Lemma~\ref{lem:sparse_e} and Theorem~\ref{thm:combined}); the
remaining four resources are the focus of Sections~\ref{sec:algorithm}
through~\ref{sec:overhead}.

We consider \emph{hard faults}: a processor either completes its
assigned work correctly, or stops responding entirely (fail-stop),
losing all data held in its local memory; the machine detects this and
allocates a replacement processor. We write $f$ for the total number
of faults over a run; we assume no further faults occur during a
recovery phase itself.

The faults may follow one of two models. In the \emph{random} model the
$f$ faulty processors are chosen independently of the algorithm, for
instance uniformly at random, as when hardware failures arrive as a
Poisson process~\cite{Daly2006,SchroederGibson2010}. A fault pattern that
the algorithm cannot handle is then acceptable if it is rare and
detected. In the \emph{adversarial} model the processors that fail are
chosen by an adversary who knows the algorithm, the weights and the data
layout, and picks the worst set of at most $f$ processors. The adversary
controls only which processors fail, not what they compute. The
algorithm must then recover from every pattern of at most $f$ faults,
since any pattern it cannot handle will be chosen. A guarantee against
the adversarial model implies one against the random model, and the
single-fault algorithm of Section~\ref{sec:algorithm} is the same in
both. For $f>1$ the two models lead to the two weight choices of
Section~\ref{sec:multiple}.

\subsection{Bilinear Algorithms and Strassen's Algorithm}
\label{sec:bilinalg}
\label{sec:strassen}
\vspace{-3pt}

Next, we recall the formalism of bilinear algorithms, which captures
Strassen's algorithm and any other fast matrix multiplication algorithm.

\begin{fact}[Existence of encoding/decoding matrices]
\label{fact:general}
Let $R$ be a ring and $g:R^p\times R^q\to R^s$ a bilinear function
performing $N$ multiplications. There exist $U\in R^{N\times p}$,
$V\in R^{N\times q}$, $W\in R^{N\times s}$ with
$g(x,y)=W^{\mathsf T}\bigl((Ux)\odot(Vy)\bigr)$ for all $x,y$, where $\odot$
is the entrywise product.
\end{fact}

For $g=(A,B)\mapsto AB$ with $A\in R^{n\times m}$, $B\in R^{m\times k}$
this gives a length-$N$ bilinear algorithm $\langle U,V,W\rangle$ for
$\langle n,m,k\rangle$, with \emph{encoding matrices} $U,V$ and \emph{decoding
matrix} $W$. The vector $m=(U\vec A)\odot(V\vec B)$ is the
\emph{point-wise multiplication phase}: only here do genuine ring
multiplications occur, while $U\vec A$, $V\vec B$ and $W^{\mathsf T}m$ use
only additions and subtractions. Every such algorithm satisfies Knuth's
triangle condition~\cite{Knuth1981}, which we do not need explicitly.
\vspace{-3pt}

Next, we recall the algorithm itself, in this formalism.
Strassen's algorithm \cite{Strassen1969} multiplies two $2\times2$ matrices $A,B$
using seven products:
$M_1=(A_{11}{+}A_{22})(B_{11}{+}B_{22})$,
$M_2=(A_{21}{+}A_{22})B_{11}$,
$M_3=A_{11}(B_{12}{-}B_{22})$,
$M_4=A_{22}(B_{21}{-}B_{11})$,
$M_5=(A_{11}{+}A_{12})B_{22}$,
$M_6=(A_{21}{-}A_{11})(B_{11}{+}B_{12})$,
$M_7=(A_{12}{-}A_{22})(B_{21}{+}B_{22})$.
It recovers $C=AB$ via $C_{11}=M_1{+}M_4{-}M_5{+}M_7$,
$C_{12}=M_3{+}M_5$, $C_{21}=M_2{+}M_4$ and
$C_{22}=M_1{-}M_2{+}M_3{+}M_6$.
Applied recursively, Strassen's algorithm computes the product of two
$2^l\times2^l$ matrices using $7^l$ multiplications, $O((2^l)^{\log_2
7})=O((2^l)^{2.807})$ total arithmetic operations rather than the
$O((2^l)^3)$ of the naive method; in this case the algorithm is
$\langle U^{\otimes l},V^{\otimes l},W^{\otimes l}\rangle$, the
$l$-fold Kronecker power of Strassen's own encoding/decoding matrices.

\subsection{Parallel and Fault Tolerant Strassen's Algorithm}
\label{sec:bfsdfs}
\vspace{-3pt}

Next, we recall the BFS-DFS parallelization of Strassen's algorithm,
and the linear-code technique we generalize to protect it.

We use all-reduce operations~\cite{BirnbaumSchwartz2018} as a black box, with the costs
recalled in Appendix~\ref{app:allreduce}.

\vspace{-3pt}\paragraph{BFS-DFS parallelization \cite{BallardEtAl2012}}
Strassen's recursion is parallelized over $P$ processors by
alternating two kinds of steps:
\begin{itemize}[leftmargin=*,topsep=2pt,itemsep=1pt,parsep=0pt]
\item In a \emph{DFS step}, all available processors compute the
seven recursive sub-products in sequence, each using the full set of
processors.
\item In a \emph{BFS step}, the processors split into seven equal
groups, one per sub-product, computed in parallel. This costs more
memory (all seven sub-problems' data coexist at once) but less
communication.
\end{itemize}
An initial run of DFS steps, chosen to fit local memory, is followed
by $l_{\mathrm{BFS}}=\log_7 P$ BFS steps.

\vspace{-3pt}\paragraph{Linear-code protection \cite{NissimSchwartzSpiizer2025}}
To protect a linear operation $U\in R^{N\times M}$ (mapping some
$\vec x\in R^M$ to $U\vec x\in R^N$) against $f$ simultaneous faults,
take a systematic generator matrix $G=\binom{I_N}{E}\in R^{(N+f)\times
N}$ of a code with full distance - every $f\times f$ minor of $E\in
R^{f\times N}$ is invertible - and form $GU\in R^{(N+f)\times M}$.
Computing $(GU)\vec x$ gives the original $U\vec x$ (its first $N$
rows) together with $f$ redundant rows $EU\vec x$. Since $EU$ is fixed
and known in advance, these redundant rows are computed directly from
$\vec x$ - not from $U\vec x$ - via a single all-reduce
(Fact~\ref{fact:allreduce}) with $\ell=f$,
run once, independently of
however $U\vec x$ itself is computed. If up to $f$ entries of $U\vec x$
are lost, the survivors together with the $f$ redundant rows recover
them exactly, since $G$ tolerates any $f$ erasures. We state this
slightly more generally than \cite{NissimSchwartzSpiizer2025}, who
apply it to a specific linear operation within their fault-tolerant
Toom-Cook algorithm; here $U$ may be any linear operation.

\begin{lemma}[Linear-code protection cost \cite{NissimSchwartzSpiizer2025}]
\label{lem:linearcost}
Protecting a linear operation $U\in R^{N\times M}$ against $f$
simultaneous faults, as above, costs a single all-reduce with $\ell=f$
over however many processors hold $\vec x$:
$(F,BW,L)=(O(fW),\,O(fW),\,O(\log P+f))$,
where $P$ is the number of such processors and $W$ is the number of
words each holds.
\end{lemma}
\vspace{-3pt}

Applied to the BFS phase's own encoding matrices $U_0,V_0$
(Section~\ref{sec:strassen}), this protects encoding, however it is
internally structured across the $l_{\mathrm{BFS}}$ BFS levels,
using two such all-reduces, one each for $U_0$ and $V_0$, computed
once rather than recreated at every level. Decoding, via $W_0$, is
instead protected by the checksum construction of
Section~\ref{sec:overhead}, the same one that protects the
point-wise phase below.

This protects encoding. Decoding is linear as well, but we protect
it with the checksum instead, reusing the same mechanism as the
point-wise phase rather than a second linear code. The point-wise
phase is different in kind: a lost product is not a linear function
of the surviving data at the moment of loss. Recovering it is this
paper's contribution.

\section{Fault Tolerant Strassen Algorithm with a Single Fault}
\label{sec:algorithm}

Next, we describe our algorithm in detail, for the case of a single
fault ($f=1$); Section~\ref{sec:multiple} generalizes it to $f>1$
simultaneous faults.

We build on the technique of Nissim, Schwartz,
and Spiizer \cite{NissimSchwartzSpiizer2025} (Section~\ref{sec:bfsdfs})
to protect the linear phases of the BFS-DFS recursion, and add a
mechanism for the point-wise multiplication phase. When the recursion
switches from DFS to BFS, we first create the point-wise code
(Section~\ref{sec:checksum}) and then the linear-phase code.
Sections~\ref{sec:variable} and~\ref{sec:recovery} describe the response
to a fault and recovery, Section~\ref{sec:correctness} proves
correctness, and Section~\ref{sec:weight2} shows that $w=2$ always works.

Fix the sub-problem at the point the recursion switches from DFS to
BFS: two $n_0\times n_0$ matrices $A_0,B_0$, where $n_0=2^{l_{\mathrm{BFS}}}$
(Section~\ref{sec:bfsdfs}). As noted in Section~\ref{sec:strassen},
multiplying $A_0,B_0$ via the BFS phase is itself a single length-$P$
bilinear algorithm for $\langle n_0,n_0,n_0\rangle$. Its
encoding/decoding matrices are $U_0=U^{\otimes l_{\mathrm{BFS}}}$,
$V_0=V^{\otimes l_{\mathrm{BFS}}}$, $W_0=W^{\otimes l_{\mathrm{BFS}}}$.
We write $m=(U_0\vec A_0)\odot(V_0\vec B_0)\in R^{P}$ for its
point-wise products, so $\vec{A_0B_0}=W_0^{\mathsf T}m$.

\subsection{Weighted Checksum and General Overview}
\label{sec:overview}

Next, we define the key object our construction is built on.
A \emph{weighted checksum} is a single scalar
formed by combining a data set with a fixed set of weights, one per
entry, so that the checksum's value reveals a lost entry once every
other entry is known. For a matrix product $C=A_0B_0$, we assign a
weight to each output entry $C_{r,c}$ rather than to $C$ directly.
Entry $(r,c)$ receives weight $w^{r+c-2}$ for a fixed $w\in R$, shown
below for $n_0=4$.
\begin{figure}[h]
\centering
\[
\begin{pmatrix}
1 & w & w^2 & w^3\\
w & w^2 & w^3 & w^4\\
w^2 & w^3 & w^4 & w^5\\
w^3 & w^4 & w^5 & w^6
\end{pmatrix}
\]
\caption{The weight $w^{r+c-2}$ assigned to output entry $(r,c)$, for
$n_0=4$. Weights repeat along anti-diagonals ($r+c$ constant).}
\Description{A four by four grid of weights; entry in row r and column c is w to the power r plus c minus 2, so the value is constant along each anti-diagonal, from 1 at the top left to w to the sixth at the bottom right.}
\label{fig:weights}
\end{figure}
Section~\ref{sec:checksum} shows that this weighted sum can be
computed without computing $C$, using only $n_0$ multiplications. A
product's contribution could cancel only if it entered two equally
weighted entries with opposite signs, e.g.\ $C_{12}$ and $C_{21}$ in
Figure~\ref{fig:weights}. Here $C_{12}=M_3+M_5$ and $C_{21}=M_2+M_4$
share no product, and Section~\ref{sec:correctness} makes this precise
for the full recursion.

\subsection{Code Creation}
\label{sec:checksum}

Next, we describe how the checksum (the code protecting the
point-wise multiplication phase) is created, when the recursion
switches from DFS steps to BFS
steps. Fix a weight
$w\in R$, avoiding a finite set of values determined only by $n_0$ and
$P$ (made precise below), and for $i=1,\dots,n_0$ set
$u_i=\sum_{r=1}^{n_0}w^{r-1}(A_0)_{r,i}$ and $v_i=\sum_{c=1}^{n_0}w^{c-1}(B_0)_{i,c}$.
The \emph{checksum} is $S = \sum_{i=1}^{n_0} u_i v_i$. Forming each
$u_i,v_i$ uses only additions and multiplications by the fixed
constants $w,w^2,\dots,w^{n_0-1}$ (computed once and reused).

Each $u_i$ depends only on column $i$ of $A_0$, and each $v_i$ only on
row $i$ of $B_0$. If these are held by disjoint groups of $P/n_0$
processors, then $u_1,\dots,u_{n_0}$ are computed by $n_0$ independent
parallel all-reduce operations (Fact~\ref{fact:allreduce}), one per
group, each over $W_0=n_0^2/P$ words, and $v_1,\dots,v_{n_0}$ by a
second such round. The critical path is that of one all-reduce over
$P/n_0$ processors, $(F,BW,L)=\bigl(O(n_0^2/P),O(n_0^2/P),O(\log(P/n_0))\bigr)$,
better than one pipelined call over all $P$ processors, which costs
$(O(n_0W_0),O(n_0W_0),O(\log P+n_0))$.

Computing $S$ costs $n_0$ further multiplications, one per $u_iv_i$,
carried out on processors disjoint from the $P$ real ones, so a fault
affects one group or the other, never both.

\begin{lemma}[Checksum identity]
\label{lem:checksum}
$S = \sum_{r,c=1}^{n_0} w^{r+c-2}\,(A_0B_0)_{r,c}$.
\end{lemma}

\begin{proof}
Expand $\sum_iu_iv_i$ and group by $(r,c)$.
\end{proof}

\subsection{Response to a Fault: Switching to a Variable Matrix}
\label{sec:variable}

Next, we describe how the algorithm responds to a fault. Suppose a single fault occurs during the point-wise multiplication
phase. It falls in exactly one of the two disjoint groups of
processors above.

\paragraph{Fault among the checksum products} Some $u_kv_k$ is lost.
The real processors are unaffected, so $m$ is computed correctly and
$\vec{A_0B_0}=W_0^{\mathsf T}m$ is already the correct answer. The
(now partly unknown) checksum $S$ is simply discarded; no recovery is
needed.

\paragraph{Fault among the real products} Some $m_j$ is lost. We do
not know its value. We replace it with a fresh indeterminate $x$ and
continue the computation \emph{symbolically}. Every subsequent
addition or subtraction in the decoding phase is then carried out on
expressions of the form (known matrix) $+\,x\cdot$(known matrix),
rather than on fixed numbers. Since decoding is linear,
\[
\vec{A_0B_0}(x)=\sum_{r\ne j}m_r(W_0)_{r,:}+x(W_0)_{j,:}=:\vec C_0+x\vec E,
\]
where $(W_0)_{r,:}$ denotes the $r$-th row of $W_0$. Both $C_0$ and
$E$ are fully computable from the surviving real products and the
fixed matrix $W_0$. Here $E$ is the reshaping of $(W_0)_{j,:}$ into an
$n_0\times n_0$ matrix. It does not depend on $A_0,B_0$ at all, only
on which product $j$ was lost. No further multiplications are needed
to reach this point: the output is now a known matrix plus one
unknown scalar times a known matrix, rather than a single unknown
matrix.

The matrix $E$ is not arbitrary: it inherits Strassen's own recursive
structure. At the outermost level of the BFS phase's Strassen
decomposition (Section~\ref{sec:strassen}), the lost leaf lies inside
exactly one of the seven top-level products $M_1,\dots,M_7$, each an
$(n_0/2)\times(n_0/2)$ matrix; call it $M_{i^\star}$. By the same
argument applied one level up, $M_{i^\star}$ itself takes the form
$M_{i^\star}^{(0)}+x\cdot E^{\mathrm{sub}}$ for a matrix
$E^{\mathrm{sub}}$ of that same size. Combining $M_{i^\star}$ with the
other six (known) products to form $C_0$ then multiplies
$E^{\mathrm{sub}}$ by whatever coefficient Strassen's own decoding
formulas (Section~\ref{sec:strassen}) assign to $M_{i^\star}$, and
that coefficient is always $0$, $+1$, or $-1$.

\begin{lemma}[Sparsity of $E$]
\label{lem:sparse_e}
For any lost product $j$ and any recursion depth $l_{\mathrm{BFS}}$,
the reshaped matrix $E^{(j)}$ has at most $n_0=2^{l_{\mathrm{BFS}}}$
nonzero entries out of $n_0^2$, each equal to $\pm1$.
\end{lemma}

\emph{Proof in Appendix~\ref{app:proofs}.}

Hence $E$ is stored as at most $n_0$ (row, column, sign) triples. The
only new data is the recovered $x$, one entry of $C_0$ (a scalar here, or
a $\mu\times\mu$ block in Section~\ref{sec:um}), held only by the
processors owning one of the at most $n_0$ positions where $E$ is
nonzero. Meanwhile the checksum, on disjoint processors, completes
normally and $S$ is correct.

\subsection{Recovery}
\label{sec:recovery}

Next, we describe how recovery works, once the checksum is no longer
needed elsewhere. It is only needed after a fault among the real
products, and happens once, right before the recursion switches back
from BFS to
DFS. At that point we hold: $C_0,E$ (Section~\ref{sec:variable}) and
the true checksum $S$. We compute
$S_0=\sum_{r,c}w^{r+c-2}(C_0)_{r,c}$ and $e=\sum_{r,c}w^{r+c-2}E_{r,c}$,
both weighted sums of data distributed across the $P$ processors, via
the all-reduce operation (Fact~\ref{fact:allreduce}), at no further
multiplication cost: only additions are needed, since $w,w^2,\dots$
are already available from Section~\ref{sec:checksum}. Because this is
an all-reduce, and not a plain reduce, every processor ends up holding
$S_0$ and $e$. Combined with $S$, each processor then solves
$x = \frac{S-S_0}{e}$
locally, without further communication, for the true value of the
lost product (this is valid whenever $e\neq0$, which the choice of $w$
guarantees). Each processor then substitutes $x$ into whatever
portion of $\vec{A_0B_0} = \vec C_0 + x\vec E$ it is responsible for.
The recursion then proceeds to the DFS phase as usual, using this
corrected value.

\subsection{Correctness}
\label{sec:correctness}

Next, we prove the correctness of our construction.

\begin{theorem}
\label{thm:correctness}
There is a finite set $\mathrm{Exc}\subset R$, of size at most
$P(2n_0-2)$, such that for any weight $w\in R\setminus
\mathrm{Exc}$, the algorithm of Sections~\ref{sec:checksum}--\ref{sec:recovery}
correctly computes $A_0B_0$ in the presence of an arbitrary single
fault during the point-wise multiplication phase.
\end{theorem}

\emph{Proof in Appendix~\ref{app:proofs}.}

\begin{corollary}[Decoding]
\label{cor:decoding}
Let $w\notin\mathrm{Exc}$ and suppose at most one fault occurs in the
point-wise phase. Then $\vec C_0+x\vec E$ with $x=(S-S_0)/e$ equals
$\vec{A_0B_0}$ (take $x=0$, $E=0$ if no real product was lost).
\end{corollary}

The choice of $w$ is made once, independent of $A,B$ and of which product
fails; it depends only on $l_{\mathrm{BFS}}$. Kronecker powers make the
whole BFS phase one flat bilinear algorithm, so a fault between levels is
a loss in one of its three phases, protected by the linear code (encoding)
or the checksum (point-wise and decoding), each created once.

\subsection{The Weight $w=2$ Always Works}
\label{sec:weight2}

Next, we show the fixed weight $w=2$ always suffices, at any
recursion depth. Theorem~\ref{thm:correctness} guarantees \emph{some} valid weight
exists, but leaves $\mathrm{Exc}$ unspecified beyond a size bound. We
now show the single fixed choice $w=2$ works at every recursion depth
$l_{\mathrm{BFS}}$, so no case-by-case selection is ever needed.

For $i\in\{1,\dots,7\}$, define the single-level polynomial
$Q_i(w) := W_{i,(1,1)} + w\bigl(W_{i,(1,2)}+W_{i,(2,1)}\bigr) + w^2\,W_{i,(2,2)}$,
where $W_{i,(\rho,\gamma)}$ is Strassen's own decoding coefficient of
$M_i$ in output position $(\rho,\gamma)\in\{1,2\}^2$
(Section~\ref{sec:strassen}). Explicitly,
$Q_1=w^2+1$, $Q_2=w-w^2$, $Q_3=w^2+w$, $Q_4=w+1$, $Q_5=w-1$, $Q_6=w^2$, $Q_7=1$.

\begin{lemma}[Recursive factorization]
\label{lem:factor}
For a failed product at path $(i_1,\dots,i_{l_{\mathrm{BFS}}})\in\{1,\dots,7\}^{l_{\mathrm{BFS}}}$,
\[
q_j(w) = \prod_{k=1}^{l_{\mathrm{BFS}}} Q_{i_k}\bigl(w^{2^{\,l_{\mathrm{BFS}}-k}}\bigr).
\]
\end{lemma}

\emph{Proof in Appendix~\ref{app:proofs}.}

\begin{proposition}
\label{prop:weight2}
Over $\mathbb Z$, $w=2$ is not a root of $q_j$ for any $j\in\{1,\dots,P\}$, at any
recursion depth $l_{\mathrm{BFS}}\ge1$.
\end{proposition}

\emph{Proof in Appendix~\ref{app:proofs}: no $Q_i$ vanishes at a real point $\ge2$, and $q_j(2)$ is a product of such values.}

Proposition~\ref{prop:weight2} says $2\in R\setminus\mathrm{Exc}$
for $R=\mathbb Z$, at every depth. (Over a finite field the integer $q_j(2)$ may vanish modulo the characteristic, so there $w$ must be chosen outside $\mathrm{Exc}$, which is possible once the field has more than $P(2n_0-2)$ elements by Theorem~\ref{thm:correctness}.) For $R=\mathbb Z$ the algorithm of Sections~\ref{sec:checksum}--\ref{sec:recovery}
is correct with $w=2$ fixed once and for all, regardless of
$l_{\mathrm{BFS}}$.

\section{Fault Tolerant Strassen Algorithm for $f>1$ Faults}
\label{sec:multiple}

Next, we generalize Section~\ref{sec:algorithm} to protect against up to
$f>1$ simultaneous faults. The generalization changes how recovery is
done, and offers two options for choosing the checksum weights.
\emph{\OptA{}} (Section~\ref{sec:optA}) tolerates every pattern of $f$
faults, even one chosen by an adversary who picks which processors
fail. It uses two-variable weights. \emph{\OptB{}}
(Section~\ref{sec:optB}) is for randomly placed faults. It keeps the
single-variable weights of Section~\ref{sec:algorithm}, which are
explicit and small. It recovers from almost all fault patterns, detects
the rare unrecoverable one before using any recovered value, and
then recomputes. Both options share one construction and one recovery
procedure, described first.

\subsection{Common Construction}
\label{sec:multi_algo}

Next, we describe the construction common to both options. Fix $f$ points
$\pi_i=(\alpha_i,\beta_i)\in R^2$, $i=1,\dots,f$ (chosen as in
Section~\ref{sec:optA} or~\ref{sec:optB}). At the point the recursion
switches from DFS to BFS, we create $f$ checksums. Checksum $i$ gives
output entry $(r,c)$ the weight $\alpha_i^{r-1}\beta_i^{c-1}$; for
$\alpha_i=\beta_i=w$ this is the weight $w^{r+c-2}$ of
Section~\ref{sec:checksum}. For $k=1,\dots,n_0$ set $u^{(i)}_k=\sum_{r}\alpha_i^{r-1}(A_0)_{r,k}$,
$v^{(i)}_k=\sum_{c}\beta_i^{c-1}(B_0)_{k,c}$ and
$S_i=\sum_{k}u^{(i)}_kv^{(i)}_k$.
The proof of Lemma~\ref{lem:checksum} applies verbatim and gives
$S_i=\sum_{r,c}\alpha_i^{r-1}\beta_i^{c-1}(A_0B_0)_{r,c}$. Each
checksum is computed on its own group of $n_0$ processors, disjoint
from the $P$ real processors and from the other $f-1$ checksum groups,
at the cost of Section~\ref{sec:checksum}.

Up to $f$ faults in total can now strike three kinds of items: a
checksum product, a real product $m_j$, or a block of the decoded output
$\vec C_0$. A fault among the products computing some $S_i$ drops that
entire checksum, exactly as in Section~\ref{sec:variable}. A lost real
product, or lost output block, is replaced by a fresh indeterminate. Let
$T$ be the set of lost real products and output blocks, $|T|=t$. Since
decoding is linear, the output becomes
$\vec{A_0B_0}\;=\;\vec C_0+\sum_{j\in T}x_j\vec E^{(j)}$,
where $C_0$ is computed from the surviving data with each lost item set
to zero, $x_j$ is the unknown correction of item $j$, and $E^{(j)}$ is
the reshaping of row $j$ of $W_0$ for a lost product (at most $n_0$
nonzero entries, Lemma~\ref{lem:sparse_e}) and the unit matrix at the
lost block for a lost output block. We never need the individual $x_j$.
We need only the total correction
$d\;=\;\sum_{j\in T}x_jE^{(j)}\;\in\;\operatorname{span}\{E^{(j)}:j\in T\}$.
Let $\rho$ be the dimension of this span and let $B\subseteq T$ index a
basis of it. Then $d=\sum_{b\in B}c_bE^{(b)}$ for unique coefficients
$c_b$, and $\rho\le t$. This is the key difference from independent
recovery. If some of the $E^{(j)}$ are linearly dependent, for instance
$E^{(M_1)}=E^{(M_6)}+E^{(M_7)}$ for Strassen's own $2\times2$ algorithm
(Section~\ref{sec:strassen}), only $\rho<t$ equations are needed, and the
individual $x_j$ stay undetermined without harming the result.

\paragraph{Recovery} Algorithm~\ref{alg:multi} states the recovery,
which runs once, right before the recursion switches back to DFS. Define
$q_b(\alpha,\beta)=\sum_{r,c}\alpha^{r-1}\beta^{c-1}E^{(b)}_{r,c}$. By
Lemma~\ref{lem:checksum}'s identity, for every surviving checksum $i$,
\[
S_i-S_{0,i}\;=\;\sum_{b\in B}c_b\,q_b(\pi_i),\qquad
S_{0,i}=\sum_{r,c}\alpha_i^{r-1}\beta_i^{c-1}(C_0)_{r,c}.
\]
Let $M=[q_b(\pi_i)]$ be the matrix of this system over the surviving
checksums $i$. The $c_b$ are determined exactly when $M$ has rank
$\rho$. Every processor tests this locally, before it uses any
recovered value. \OptA{} (Section~\ref{sec:optA}) guarantees that the
test succeeds for every fault pattern. \OptB{}
(Section~\ref{sec:optB}) allows it to fail, and then recomputes.

\begin{algorithm}[t]
\caption{Recovery from a set $T$ of lost products and output blocks}
\label{alg:multi}
\begin{algorithmic}[1]
\Require $C_0$, the lost set $T$, surviving checksums $S_i$
\State $S_{0,i}\gets\sum_{r,c}\alpha_i^{r-1}\beta_i^{c-1}(C_0)_{r,c}$ for each surviving $i$ \Comment{pipelined all-reduce, $\ell=f$}
\State $B\gets$ a maximal linearly independent subset of $\{E^{(j)}\}_{j\in T}$; $\rho\gets|B|$
\State $M\gets[q_b(\pi_i)]_{i\text{ surviving},\,b\in B}$
\If{$\operatorname{rank}M<\rho$} \Return \textup{\textsc{Fail}} \Comment{only in \OptB{}}
\EndIf
\State solve $M c=(S_i-S_{0,i})_i$ for $c$ \Comment{local}
\State \Return $C_0+\sum_{b\in B}c_bE^{(b)}$
\end{algorithmic}
\end{algorithm}

Every processor performs steps 2 to 6 locally, since it knows $T$ and
$W_0$. Evaluating one $q_b(\pi_i)$ takes $O(\log P)$ arithmetic
operations, by the factorization of Lemma~\ref{lem:factor2} below
(a lost output block has $q_b=\alpha^{r-1}\beta^{c-1}$), and the
rank test and solve take $O(f^3)$ operations. Both are independent of $n$.
Section~\ref{sec:variable}'s storage argument carries over: the
coefficients $c_b$ are at most $f$ values, and every $E^{(b)}$ has at
most $n_0$ nonzero entries, so only processors holding one of the at
most $fn_0$ affected block positions store anything extra.

\begin{lemma}[Two-variable factorization]
\label{lem:factor2}
For a product at path $(i_1,\dots,i_{l_{\mathrm{BFS}}})$,
\[
q_j(\alpha,\beta)=\prod_{k=1}^{l_{\mathrm{BFS}}}Q_{i_k}\bigl(\alpha^{2^{l_{\mathrm{BFS}}-k}},\beta^{2^{l_{\mathrm{BFS}}-k}}\bigr),
\]
where $Q_i(\alpha,\beta)=W_{i,(1,1)}+\alpha W_{i,(2,1)}+\beta W_{i,(1,2)}+\alpha\beta W_{i,(2,2)}$.
\end{lemma}

\begin{proof}
As for Lemma~\ref{lem:factor}, with $\alpha^{n_0/2},\beta^{n_0/2}$ in the row and column directions.
\end{proof}

\subsection{\OptA{}: Worst-Case Faults}
\label{sec:optA}

Next, we give the option that tolerates every pattern of $f$ faults,
including one chosen by an adversary who decides which processors
fail. The adversary controls only which processors fail, not what they
compute: faults are fail-stop (Section~\ref{sec:model}). \OptA{} uses two-variable weights,
$\alpha_i,\beta_i$ independent.

\paragraph{Why two variables} The weight
$w^{r+c-2}$ is constant along each anti-diagonal of $C_0$, so
$q_j(w)$ depends only on the anti-diagonal sums of $E^{(j)}$, and two
products whose $E$ matrices agree in these sums cannot be told apart by
any choice of $w$. This does occur. At $n_0=4$, by Lemma~\ref{lem:factor},
the products at paths $(4,7)$ and $(7,1)$ both have $q(w)=w^2+1$, so no
pair of single-variable weights separates them; $4$ of the $1176$
pairs of products at $n_0=4$ behave this way. With two variables, the
same two products have $q_{(4,7)}=1+\alpha^2$ and
$q_{(7,1)}=1+\alpha\beta$ (Lemma~\ref{lem:factor2}), which are not
proportional. For a single fault, Section~\ref{sec:algorithm} is
unaffected: its weight $w=2$ is the case $\alpha=\beta=2$.

\paragraph{Correctness} Let $\mathcal I$
denote the set of all items that can be lost with a recoverable value:
the $P$ products and the output blocks, each with its matrix $E^{(j)}$.
We assume $R$ is an integral domain and work in its field of fractions
when solving; the final output has entries in $R$, since
$d=\sum_jx_jE^{(j)}$ with $x_j\in R$.

\begin{theorem}
\label{thm:multi}
There is a proper subvariety $\mathrm{Exc}\subset R^{2f}$ such that for
any points $(\pi_1,\dots,\pi_f)\notin\mathrm{Exc}$, the algorithm of
Section~\ref{sec:multi_algo} correctly computes $A_0B_0$ in the
presence of any $f$ or fewer faults in total among the real products,
the checksum products, and the decoding output blocks.
\end{theorem}

\emph{Proof in Appendix~\ref{app:proofs}: expanding $\Delta_{T,I}$ by the Cauchy-Binet formula~\cite{HornJohnson2013} gives a nonzero polynomial, since distinct column sets give distinct monomials.}

Theorem~\ref{thm:multi} places no restriction on $f$ other than the
cost of $f$ checksums, and needs no independence hypothesis on the
$E^{(j)}$: dependent matrices only lower the number of equations used.
The symmetric case $\alpha_i=\beta_i$ would require
the polynomials $q_j$ to be linearly independent, which fails for the
pairs above. \OptB{} (Section~\ref{sec:optB}) accepts this failure.

\paragraph{Choosing the points} As in the single-fault case
(Section~\ref{sec:weight2}), the choice is made once, offline, and
depends only on $n_0$ and $f$. Over an infinite integral domain such
as $\mathbb Z$, almost every tuple works by Theorem~\ref{thm:multi}.
Over a finite field $\mathbb F_q$, a nonzero polynomial of total
degree $D$ has a non-root whenever $q>D$. Here $\Delta_{T,I}$ has degree at most $f(2n_0-2)$ and there are
at most $(2(P+n_0^2+1))^f$ triples $(T,B,I)$, so $q>(2(P+n_0^2+1))^f\cdot2fn_0$
suffices, a field of $O(f\log P)$ bits.

We also verified explicit points by exhaustive computation. At $n_0=4$ the points $(2,6),(4,2)$ satisfy
$\Delta_{T,I}\ne0$ for all $2145$ sets of at most two lost items, and
the same two points do so for all $83028$ such sets at $n_0=8$, both
including lost output blocks. The largest weight is $12^{n_0-1}$, which is
about $2^{10.8}$ at $n_0=4$ and $2^{25.1}$ at $n_0=8$. The same two points also
satisfy this for all $3531153$ such sets at $n_0=16$ (largest weight about $2^{53.8}$).
For $f=2$ and larger $n_0$ we count failing pairs exactly instead of testing determinants (Appendix~\ref{app:proofs}); the points $(2,6),(4,2)$ have no failing pair for every $n_0=2^l$ up to $n_0=1024$, which certifies them for $f=2$. At $n_0=4$, $f=3$ the points
$(30,32),(26,15),(8,33)$ do so for all $45825$ sets of at most three
items. These certificates are exact, since a determinant that is
nonzero modulo a prime is nonzero over $\mathbb Z$.

\subsection{\OptB{}: Random Faults}
\label{sec:optB}

Next, we give the option for randomly placed faults. It gives up the
guarantee for every pattern, in exchange for explicit, small weights
and no offline search. Take $\alpha_i=\beta_i=w_i$ for distinct integers
$w_1,\dots,w_f$, for instance $(2,4)$ for $f=2$ and $(2,4,6)$ for $f=3$.
These are the weights of Section~\ref{sec:algorithm}, and creating each
checksum costs exactly what it did there. The recovery is
Algorithm~\ref{alg:multi}, where the rank test may now fail.

\begingroup\tightthm
\setlength{\topsep}{2pt plus 1pt}\setlength{\partopsep}{0pt}
\begin{theorem}
\label{thm:optB}
Let at most $f$ faults occur, and run Algorithm~\ref{alg:multi} with
single-variable weights. If it returns a matrix, that matrix equals
$A_0B_0$. It returns \textup{\textsc{Fail}} exactly when $\operatorname{rank}M<\rho$, a
condition that depends only on the set of lost items, never on the data
$A,B$. Every processor reaches the same decision locally, before using
any recovered value, and on \textup{\textsc{Fail}} the algorithm recomputes
from the start.
\end{theorem}

\begin{proof}
By Lemma~\ref{lem:checksum} the true correction satisfies $Mc=(S_i-S_{0,i})_i$.
If $\operatorname{rank}M=\rho$ the solution is unique, so the output is $C_0+d=\vec{A_0B_0}$.
$M$ depends only on $T$, the weights and the surviving checksums.
\end{proof}
\endgroup
\vspace{-4pt}

Hence \OptB{} never returns a wrong answer. Its only cost is a
recomputation, and it is paid only for the rare patterns with
$\operatorname{rank}M<\rho$. Two lost products fail when their
polynomials $q_j(w)$ are proportional, as in
Section~\ref{sec:optA}, or when a weight happens to be a common root.
Two lost output blocks on the same anti-diagonal always fail, since the
single-variable weight cannot tell them apart.
\paragraph{Cost} Suppose the $f$ lost items are uniformly distributed
over the items counted in Table~\ref{tab:options}, and each recomputation
faces fresh independent faults. If a fraction $p$ of patterns is
unrecoverable, the expected number of runs is $1/(1-p)$, so the expected
extra cost is at most $p/(1-p)$ of one run. For $f=2$ and weights
$(2,4)$ this is about $1.1\%$ at $n_0=4$, and the measured fraction
(Table~\ref{tab:options}) falls by a factor of about $30$ each time
$n_0$ grows by a factor of $4$, to $3\cdot10^{-8}$ at $n_0=1024$. We
measured this for $f=2$ only, and prove no rate. At $f=3$ with weights
$(2,4,6)$ the fractions at $n_0=4$ and $n_0=8$ are $3.85\%$ and $0.90\%$.

\paragraph{Coefficient size} Weights equal to $1$ are never used, since
they make many products indistinguishable. Over $\mathbb Z$ the
largest weight of the single-variable checksum is $w^{2(n_0-1)}$, which is
$4(n_0-1)$ bits for $(2,4)$ and $3.17(n_0-1)$ bits for $(2,3)$, against
$3.58(n_0-1)$ bits for the certified points of \OptA{}
(Section~\ref{sec:optA}). So the saving is modest: about
$12\%$ of the bits for $(2,3)$, at the price of a larger unrecoverable
fraction, and none for $(2,4)$ (Table~\ref{tab:options}). \OptB{} is thus worth choosing for the failure model it targets, a
rare recomputation instead of a guarantee, and \OptA{} when no pattern may fail.

\section{Overhead Analysis}
\label{sec:overhead}

\begingroup\compactsize

Next, we quantify the overhead of our construction in the resource model
of Section~\ref{sec:model}, comparing the fault-tolerant resources
$(P',M',F',BW',L')$ with the fault-free $(P,M,F,BW,L)$ of the BFS-DFS
algorithm, in the unlimited memory (Section~\ref{sec:um}) and limited
memory (Section~\ref{sec:lm}) regimes of Ballard et
al.~\cite{BallardEtAl2012}. We write the switch-point size as
$n_0=P^{\log_7 2}$. The checksum protects the point-wise phase and decoding
against $f$ faults, and a linear code (Section~\ref{sec:bfsdfs}) protects encoding.

\subsection{Unlimited Memory}
\label{sec:um}

Next, we analyze the unlimited memory case, where no DFS steps are needed and the
switch-point size equals the full problem size, $P^{\log_7 2}$: this
is the setting of Sections~\ref{sec:algorithm}--\ref{sec:multiple}
throughout. We analyze it first because it is the regime in which the
BFS-DFS schedule attains its lowest communication cost
\cite{BallardEtAl2012}, so the overhead of fault tolerance is most
visible there. Section~\ref{sec:lm} then treats the limited memory case.

\begin{theorem}
\label{thm:combined}
Protecting the BFS-DFS-parallelized algorithm against $f$ faults over
the run, in the point-wise multiplication phase and in each of the
additive phases (encoding with the linear code of
Section~\ref{sec:bfsdfs}, and decoding and the point-wise phase with
the checksum construction of Sections~\ref{sec:algorithm}
and~\ref{sec:multiple}) uses resources
$P'=P+fP^{\log_7 2}+f$, $M'=M+O(f\mu^2)$ with $\mu=n/P^{\log_7 2}$, $F'=F+f\cdot o(F)$, $BW'=BW\cdot O(1+fP^{2\log_7 2-1})$, and $L'=L+O(\log P+f)$.
\end{theorem}

\begin{proof}
\proofpar{Base case} The Kronecker power $U_0=U^{\otimes l_{\mathrm{BFS}}}$
acts on a $P^{\log_7 2}\times P^{\log_7 2}$ matrix, so the entries of $A_0,B_0$
are $\mu\times\mu$ blocks, $\mu=n/P^{\log_7 2}$. Strassen's decoding
coefficients stay scalar, so $e$ and $q_b(\pi_i)$ stay scalar while
$S,S_0$ become matrices, and $x=(S-S_0)/e$ recovers the lost block.

\proofpar{Memory} By Lemma~\ref{lem:sparse_e}, each of the at most $f$
recovered values is needed only by the processors holding one of at most
$n_0$ block positions of $C_0$. Each such processor stores at most $f$
extra $\mu\times\mu$ blocks, so $M'=M+O(f\mu^2)$.

\proofpar{Processors and flops} The $f$ checksum groups use
$fP^{\log_7 2}$ processors, one block product each, and encoding and
decoding share $f$ more dedicated processors, so $P'=P+fP^{\log_7 2}+f$.
No processor does more than one $\mu\times\mu$ product,
$O(\mu^{\omega_0})=O(n^{\omega_0}/P)=O(F)$, and the critical path is the
same for any $f$.

\proofpar{Communication} Checksum creation, recovery, encoding and
decoding each cost $(F,BW,L)=(O(fW),O(fW),O(\log P+f))$, where
$W=n^2/P=BW\cdot P^{2\log_7 2-1}$ is a processor's whole share of the
relevant matrix, an upper bound we do not claim is tight. Creation uses
Fact~\ref{fact:allreduce} with $\ell=f$ over the $P/P^{\log_7 2}$ real
processors holding one column of $A_0$ (or row of $B_0$). Recovery
computes $S_{0,1},\dots,S_{0,f}$ by one pipelined all-reduce over all $P$
processors. The values $q_b(\pi_i)$ and the $O(f)\times O(f)$ solve are
local, in $O(f^2\log P+f^3)$ operations independent of $n$
(Lemma~\ref{lem:factor2}). Encoding uses the linear code of
Nissim et al.~\cite{NissimSchwartzSpiizer2025}
(Lemma~\ref{lem:linearcost}). Decoding uses the same checksum
construction, with a lost block of $C_0$ replaced by a matrix-valued
indeterminate of degree one, as in Section~\ref{sec:variable}. Both
span the whole recursion and are applied once. Their contribution to
$F'$ is $o(F)$, since $BW\cdot P^{2\log_7 2-1}/F=n^{2-\omega_0}\to0$.
The point-wise and additive phases run in sequence, so their costs add,
which gives the stated resources.
\end{proof}

\subsection{Limited Memory}
\label{sec:lm}

Next, we analyze the limited memory case. When $M$ is too small for the unlimited memory case, an initial run of
$l_{\mathrm{DFS}}$ DFS steps is needed before switching to BFS
(Section~\ref{sec:bfsdfs}). Ballard et al.~\cite{BallardEtAl2012} show the
unlimited memory case needs $M=\Omega(n^2/P^{2\log_7 2})$; for smaller $M$
the switch-point size becomes $\sqrt M\,P^{\log_7 2}$ instead of $P^{\log_7 2}$.
Since a DFS step needs no communication of its own, we repeat the unlimited
memory construction once per DFS leaf, $\bigl(n/(\sqrt M\,P^{\log_7 2})\bigr)^{\omega_0}$
times, with $\omega_0=\log_2 7$, as in~\cite{BallardEtAl2012,BirnbaumSchwartz2018}.
Every leaf is protected against $f$ faults, since we do not know in
advance which leaf will suffer them.

\begin{corollary}
\label{cor:lm}
In the limited memory case, with switch-point size $\sqrt
M\,P^{\log_7 2}$ as above, write $R=\bigl(n/(\sqrt
M\,P^{\log_7 2})\bigr)^{\omega_0}$ for the number of DFS leaves.
Protecting the BFS-DFS-parallelized algorithm this way, against $f$
faults per leaf, uses
resources $P'=P+fP^{\log_7 2}+f$, $M'=M+O(fM)$, $F'=F+BW\cdot O(fP^{2\log_7 2-1})$, $BW'=BW\cdot O(1+fP^{2\log_7 2-1})$, and $L'=O\bigl(L\cdot(1+\tfrac{f}{\log P})\bigr)$.
\end{corollary}

\emph{Proof in Appendix~\ref{app:lm}: each DFS leaf repeats the unlimited-memory construction, whose processors and extra blocks are reused, while $F',BW'$ scale with the number of leaves $R$ and cancel against the baselines.}
\endgroup

\section{Discussion and Future Work}
\label{sec:discussion}

We provide a fault tolerant Strassen algorithm that needs no recomputation for
\OptA{}, and only a rare one for \OptB{}. Compared to Birnbaum et
al.~\cite{BirnbaumNissimSchwartz2020} at their best-latency setting $d=2$, our
latency depends on $f$ only additively, and for $f$ not too large we also reduce
the additional processors and the communication
(Table~\ref{tab:comparison}).

\vspace{-3pt}\paragraph{Generalizing, arithmetic and fault models} The technique
generalizes trivially to every bilinear algorithm (Appendix~\ref{sec:other}),
up to one gap: an explicit universal weight, as for $w=2$ in
Section~\ref{sec:weight2}, is proven only for Strassen's algorithm. We work
over exact arithmetic, the integers or a large finite field
(Section~\ref{sec:notation}); fast matrix multiplication is already less
stable than the classical algorithm element-wise, though stable
normwise~\cite{BiniLotti1980,DemmelDumitriuHoltzKleinberg2007}, and
extending our recovery step, which divides by a determinant, to floating
point needs a conditioning analysis, left for future work. We address
fail-stop faults only. Our checksum $S$ is a quantity every correct run must
match, which suggests it can \emph{detect} a soft fault; whether it can
\emph{locate} and correct one, and at what overhead, is open.

\vspace{-3pt}\paragraph{Multiple faults} Section~\ref{sec:multiple} protects against any
$f$ faults with two-variable weights (\OptA{}), or against almost all
random patterns with small single-variable weights and recomputation
otherwise (\OptB{}). Both recover the total correction rather than
each lost value, and cost $f$ checksum groups of $n_0$ processors each.
For \OptB{} we measured the unrecoverable fraction only for $f=2$
(and $f=3$ at $n_0\le8$) (Table~\ref{tab:options}) and prove no rate. Whether fewer than $f$ additional checksums can
suffice for every pattern, for instance by exploiting the sparsity of
the matrices $E^{(j)}$ (Lemma~\ref{lem:sparse_e}), is open. We certify
explicit points only for $f=2$ (up to $n_0=1024$) and $f=3$ at $n_0=4$
(Section~\ref{sec:optA}); for general $n_0$ we rely on the
existence argument of Theorem~\ref{thm:multi}.

\vspace{-3pt}\paragraph{Optimality and tradeoffs} We prove no lower bound on the
overhead, so whether the $fP^{0.3562}+f$ additional processors and the
communication of Table~\ref{tab:comparison} are necessary is open. At
Birnbaum et al.'s setting $d=\log_7P$ they use fewer additional
processors than we do (Figure~\ref{fig:costs}), so a construction that
matches their processor count at our latency and communication, or a
proof that the three cannot be minimized together, would settle the
tradeoff. Two further directions are an analytic bound on the
unrecoverable fraction of \OptB{} as a function of $n_0$ and the weights,
which we only measured, and explicit weights of bit length sublinear in
$n_0$ for \OptA{}, since ours grow linearly over the integers
(Table~\ref{tab:options}).

\vspace{-3pt}\paragraph{Implementation} Our analysis is asymptotic. An
implementation, benchmarked against Birnbaum et
al.~\cite{BirnbaumNissimSchwartz2020} and checkpoint-restart, would
show whether Table~\ref{tab:comparison}'s gains
translate at realistic $f,P$, and expose constant-factor costs
not captured here.

\vspace{-6pt}
\begin{acks}
Supported by European Union (ERC, EACTP, 101142020), the Israel Science Foundation (grant number 514/20) and from the Len Blavatnik and the Blavatnik Family Foundation. Views and opinions expressed are however those of the author(s) only and do not necessarily reflect those of the European Union or the European Research Council Executive Agency. Neither the European Union nor the granting authority can be held responsible for them.
\end{acks}

\vspace{2pt}
\noindent\textbf{Disclosure of AI Use.}\ The author used
Claude (Anthropic) as an assistant during this work: for checking
derivations and citations, for writing and testing verification scripts,
for LaTeX typesetting, and for editing the text. The author is fully
responsible for the content of this submission.

\clearpage
\bibliographystyle{ACM-Reference-Format}
\bibliography{references}

\appendix
\section{Other Fast Matrix Multiplication Algorithms}
\label{sec:other}

Our construction extends beyond Strassen's algorithm:
little of it is actually specific to Strassen. We make this precise
in two directions: other fast algorithms in place of Strassen's own,
and \emph{hybrid} algorithms, whose recursive calls are themselves to
a different fast - or classical - algorithm.

\subsection{Other Fast Algorithms}
\label{sec:other_single}

Next, we show our construction extends to any fast matrix
multiplication algorithm - any \emph{bilinear algorithm}
$\langle U,V,W\rangle$ (Fact~\ref{fact:general}), by definition.

\begin{theorem}
\label{thm:other_general}
Let $\langle U,V,W\rangle$ be a bilinear algorithm for $\langle
n_1,n_1,n_1\rangle$ over $R$, using $N$ multiplications, in which
for every row $i$ of $W$ the polynomial
$Q_i(w)=\sum_{\rho,\gamma}W_{i,(\rho,\gamma)}w^{\rho+\gamma-2}$ is nonzero.
Applied recursively $l$ times in place of
Strassen's algorithm, with $U_0=U^{\otimes l}$, $V_0=V^{\otimes l}$,
$W_0=W^{\otimes l}$, and with the checksum construction of
Sections~\ref{sec:checksum}--\ref{sec:recovery} applied verbatim to
this $(U_0,V_0,W_0)$ in place of Strassen's own, there is a finite set
$\mathrm{Exc}\subset R$ such that for any weight $w\in R\setminus
\mathrm{Exc}$, the resulting algorithm correctly computes $A_0B_0$ in
the presence of an arbitrary single fault during the point-wise
multiplication phase.
\end{theorem}

\begin{proof}
As for Theorem~\ref{thm:correctness}, with $N$ in place of $7$. The proof of
Lemma~\ref{lem:factor} uses only that $W_0$ is a Kronecker power, so
$q_j(w)=\prod_kQ_{i_k}\bigl(w^{n_1^{\,l-k}}\bigr)$, a product of nonzero
polynomials, hence a nonzero polynomial of bounded degree.
\end{proof}

The hypothesis on $Q_i$ holds, for instance, when the coefficients of each row
share a sign or lie on distinct anti-diagonals. It can fail, for instance for a product that
enters $C_{12}$ and $C_{21}$ with opposite signs, which receive the same weight.
For such algorithms, the two-variable weights of Section~\ref{sec:multiple}
need only that every row of $W$ is nonzero, which holds for any bilinear algorithm
that does not waste a multiplication, since a zero row means a product that
contributes to no output entry and could be dropped. Theorem~\ref{thm:other_general}
is exactly Theorem~\ref{thm:correctness}, stated for an arbitrary such
algorithm in place of Strassen's own. The multi-fault
Theorem~\ref{thm:multi} extends in the same way: its proof uses only
the matrices $E^{(j)}$, so it holds verbatim for any $(U_0,V_0,W_0)$
whose $W_0$ has no zero row, including the hybrid algorithms below.

What does not transfer automatically is
Proposition~\ref{prop:weight2}'s explicit weight $w=2$: its proof uses
Strassen's decoding coefficients being restricted to $0,\pm1$,
together with the recursive factorization of Lemma~\ref{lem:factor},
which uses Strassen's own $2\times2$ recursive structure. A different
fast algorithm, with its own decoding coefficients and its own
recursive arity $N$, would need its own version of this argument - the
same strategy, of factoring the polynomial level by level
(Lemma~\ref{lem:factor}'s proof uses only that $W_0$ is a Kronecker
power, not the specific entries of $W$) and then checking that no
single-level factor vanishes at growing powers of a candidate weight
- but not necessarily the same number $2$.

\subsection{Hybrid Algorithms}
\label{sec:other_hybrid}

Next, we show our construction extends to hybrid algorithms too.

\begin{lemma}[Composition]
\label{lem:composition}
Let $\langle U_1,V_1,W_1\rangle$ be a bilinear algorithm for $\langle
n_1,m_1,k_1\rangle$ over $R$, using $N_1$ multiplications, and let
$\langle U_2,V_2,W_2\rangle$ be a bilinear algorithm for $\langle
n_2,m_2,k_2\rangle$, using $N_2$ multiplications. Then $\langle
U_1\otimes U_2,\ V_1\otimes V_2,\ W_1\otimes W_2\rangle$ is a bilinear
algorithm for $\langle n_1n_2,\,m_1m_2,\,k_1k_2\rangle$, using
$N_1N_2$ multiplications.
\end{lemma}

\begin{proof}
Index $\vec A,\vec B,\vec C$ block-recursively, with the outer
$\langle n_1,m_1,k_1\rangle$ coordinate first. The outer algorithm combines
blocks and the inner one combines entries within each block, which is the
Kronecker product of the encoding and decoding maps.
\end{proof}

This is exactly the composition Section~\ref{sec:strassen} uses for
$U_0=U^{\otimes l_{\mathrm{BFS}}}$ in the uniform case, where the same
$\langle U,V,W\rangle$ is Kronecker-powered at every level;
Lemma~\ref{lem:composition} places no such requirement on
$\langle U_1,V_1,W_1\rangle$ and $\langle U_2,V_2,W_2\rangle$ being
the same algorithm, or on the order of composition. In particular,
classical matrix multiplication is itself a bilinear algorithm - the
$0/1$ indicator matrices of $C_{i,j}=\sum_l A_{i,l}B_{l,j}$ - so
Lemma~\ref{lem:composition} applies with either factor classical.

\begin{corollary}
\label{cor:hybrid}
Let $\langle U_1,V_1,W_1\rangle,\dots,\langle U_l,V_l,W_l\rangle$ each
be bilinear algorithms for $\langle n_i,n_i,n_i\rangle$, $i=1,\dots,
l$, possibly different from one another and possibly classical
multiplication, in which every $Q_i$ of each $W_i$ is nonzero. Applying
them in sequence, one per level of the recursion, in place of a
single algorithm applied $l$ times, with $U_0=U_1\otimes\cdots\otimes
U_l$, $V_0=V_1\otimes\cdots\otimes V_l$, $W_0=W_1\otimes\cdots\otimes
W_l$, and with the checksum construction of
Sections~\ref{sec:checksum}--\ref{sec:recovery} applied to this
$(U_0,V_0,W_0)$, there is a finite set $\mathrm{Exc}\subset R$ such
that for any weight $w\in R\setminus\mathrm{Exc}$, the resulting
algorithm correctly computes $A_0B_0$ in the presence of an arbitrary
single fault during the point-wise multiplication phase.
\end{corollary}

\begin{proof}
By Lemma~\ref{lem:composition} and induction, $\langle U_0,V_0,W_0\rangle$ is a
bilinear algorithm, and $q_j$ is a product of the nonzero polynomials $Q_i$ of
the factors. Then proceed as in the proof of Theorem~\ref{thm:other_general}.
\end{proof}

Corollary~\ref{cor:hybrid} covers a common practical pattern: using a
fast algorithm for large sub-problems, and switching to classical
multiplication once the recursion reaches small base cases, to avoid
a fast algorithm's overhead where it does not pay off.

\section{All-Reduce Operations}
\label{app:allreduce}

\begin{fact}[All-reduce \cite{BirnbaumSchwartz2018}]
\label{fact:allreduce}
Given $P$ processors each holding $W$ words, a single weighted sum of
their data can be computed via an all-reduce operation with resources
$(F,BW,L)=(O(W),O(W),O(\log P))$. Given $P+\ell$ processors, $\ell$
independent weighted sums of the data on $P$ of them can be computed
on the remaining $\ell$ processors, by pipelining the $\ell$
all-reduce operations, with resources $(F,BW,L)=(O(\ell W), O(\ell
W), O(\log P+\ell))$.
\end{fact}

\section{Deferred Proofs}
\label{app:proofs}
\label{app:lm}

\begin{proof}[Proof of Lemma~\ref{lem:sparse_e}]
Induction on $l_{\mathrm{BFS}}$. Each of Strassen's seven products
appears in at most two of the four decoding formulas, with coefficient
$\pm1$, which is the base case. At depth $l$, $E$ is $\pm E^{\mathrm{sub}}$ placed
in at most two of the four quadrants, so the nonzero count at most doubles.
\end{proof}

\begin{proof}[Proof of Lemma~\ref{lem:factor}]
Induction on $l_{\mathrm{BFS}}$. For $l_{\mathrm{BFS}}=1$, $E^{(j)}$ is
exactly row $i_1$ of $W$ reshaped to $2\times2$, so $q_j(w)=Q_{i_1}(w)$
by definition. For the inductive step, write $n_0=2^{l_{\mathrm{BFS}}}$
and split the $n_0\times n_0$ grid of exponents into a $2\times2$ array
of $(n_0/2)\times(n_0/2)$ blocks, indexed by $(R,C)\in\{0,1\}^2$ at the
outer level and $(\rho,\gamma)$ within each block. Since $E^{(j)}
= W_{i_1,:}\otimes E^{(j')}$ for the sub-path $j'=(i_2,\dots,i_{l_{\mathrm{BFS}}})$
(the same block-Kronecker composition verified when relating $U_0,V_0,W_0$
to $U,V,W$), and $w^{r+c-2}$ factors as $(w^{n_0/2})^{R+C}\cdot
w^{\rho+\gamma-2}$ on this grid, the double sum over $(R,C)$ and
$(\rho,\gamma)$ separates into $Q_{i_1}(w^{n_0/2})$ times the
$(n_0/2)$-sized sum for $j'$, which is $\prod_{k=2}^{l_{\mathrm{BFS}}}
Q_{i_k}(w^{2^{l_{\mathrm{BFS}}-k}})$ by the inductive hypothesis.
\end{proof}

\begin{proof}[Proof of Proposition~\ref{prop:weight2}]
The roots of $Q_1,\dots,Q_7$ are $\{\pm i\}$, $\{0,1\}$, $\{-1,0\}$,
$\{-1\}$, $\{1\}$, $\{0\}$ and $\emptyset$, so no $Q_i$ vanishes at a real
$v\ge2$. By Lemma~\ref{lem:factor}, $q_j(2)$ is a product of such values
$Q_{i_k}(2^{2^{l_{\mathrm{BFS}}-k}})$, each at a point $\ge2$, hence nonzero.
\end{proof}

\begin{proof}[Proof of Theorem~\ref{thm:correctness}]
If no fault occurs, or if the fault is among the checksum products,
correctness was already argued in Section~\ref{sec:variable}. Suppose
the fault is among the real products, at some fixed but arbitrary
index $j$, with true (unknown) value $x^\star$. By linearity of the
true decoding, $\vec{A_0B_0} = \vec C_0 + x^\star\vec E$, the same
identity used symbolically in Section~\ref{sec:variable} but now with
$x=x^\star$ substituted. By Lemma~\ref{lem:checksum} applied to the
true product $A_0B_0$,
$S = \sum_{r,c} w^{r+c-2}(C_0+x^\star E)_{r,c} = S_0 + x^\star e$.
Provided $e\neq0$, this gives $x^\star=(S-S_0)/e$ exactly as computed
in Section~\ref{sec:recovery}, so the recovered value is correct, and
hence so is $\vec C_0+x\vec E$ after substitution.

It remains to choose $w$ so that $e\neq0$ for \emph{every} possible
choice of failed index $j\in\{1,\dots,P\}$ simultaneously. Each of the
$P$ products has its own polynomial in $w$, namely the coefficient
of $x$ in $S$ if that product is the one that fails, and it
suffices to choose $w$ that is a root of none of them. Fix $j$ and
write $E^{(j)}$ for the corresponding
sensitivity matrix (the reshaping of the $j$-th row of $W_0$). Every
row of $W$ is nonzero, since each $M_i$ appears with nonzero
coefficient in at least one of $C_{11},C_{12},C_{21},C_{22}$
(Section~\ref{sec:strassen}). Hence every row of
$W_0=W^{\otimes l_{\mathrm{BFS}}}$, and in particular $E^{(j)}$,
is nonzero as well. The polynomial is
$q_j(w) := \sum_{r,c=1}^{n_0} w^{r+c-2}E^{(j)}_{r,c}$.
It is not identically zero: by Lemma~\ref{lem:factor} it is a product of
the nonzero polynomials $Q_{i_k}(w^{2^{l_{\mathrm{BFS}}-k}})$. (That
$E^{(j)}\neq0$ alone would not suffice, since entries on one anti-diagonal
may cancel.) Hence $q_j$ has at most
$2n_0-2$ roots. Taking $\mathrm{Exc}=\bigcup_{j=1}^{P}\{w: q_j(w)=0\}$,
a finite set of size at most $P(2n_0-2)$, any $w\notin
\mathrm{Exc}$ satisfies $q_j(w)=e\neq0$ for every $j$, as required.
\end{proof}

\begin{proof}[Proof of Theorem~\ref{thm:multi}]
Fix $T\subseteq\mathcal I$ with $|T|\le f$, a basis $B\subseteq T$ of
$\operatorname{span}\{E^{(j)}:j\in T\}$ with $|B|=\rho$, and a set $I$ of
$\rho$ checksum indices. Let $\varphi(\alpha,\beta)\in R^{n_0^2}$ be the
vector with entries $\alpha^{r-1}\beta^{c-1}$, so that
$q_b(\pi)=\langle\varphi(\pi),\vec E^{(b)}\rangle$. Then
$\Delta_{T,I}=\det[q_b(\pi_i)]_{i\in I,b\in B}=\det(\Phi_IE_B^{\mathsf T})$,
where $\Phi_I\in R^{\rho\times n_0^2}$ has rows $\varphi(\pi_i)$ and
$E_B\in R^{\rho\times n_0^2}$ has rows $\vec E^{(b)}$.
By the Cauchy-Binet formula~\cite{HornJohnson2013},
$\Delta_{T,I}=\sum_S\det(\Phi_{I,S})\det(E_{B,S})$ over $\rho$-subsets $S$
of the columns. Since $E_B$ has rank $\rho$, some $S^\star$ has
$\det(E_{B,S^\star})\ne0$. Each $\det(\Phi_{I,S})$ expands into
monomials $\prod_{i\in I}\alpha_i^{a_{\sigma(i)}}\beta_i^{b_{\sigma(i)}}$
over bijections $\sigma:I\to S$, where $(a_s,b_s)$ are the distinct
exponent pairs of the columns. Distinct pairs $(S,\sigma)$ give distinct
monomials, so no term cancels, and the coefficient of the monomials
from $S^\star$ is $\pm\det(E_{B,S^\star})\ne0$. Hence $\Delta_{T,I}$ is
a nonzero polynomial in $R[\pi_i:i\in I]$.

Let $\mathrm{Exc}$ be the union of the varieties $V(\Delta_{T,I})$,
lifted to $R^{2f}$, over all choices of $(T,B,I)$ above. There are
finitely many, so $\mathrm{Exc}$ is a proper subvariety
(Section~\ref{sec:notation}). Take $\pi\notin\mathrm{Exc}$ and any
fault pattern with $b'$ lost checksums and a set $T$ of lost products
and output blocks, $|T|+b'\le f$. At least $f-b'\ge|T|\ge\rho$ checksums
survive, so Algorithm~\ref{alg:multi} can pick $I$ among them, and
$\Delta_{T,I}\ne0$ makes the system uniquely solvable. Its solution is
the true coefficients $c_b$, because the true $d$ satisfies the system
by Lemma~\ref{lem:checksum}, and $C_0+\sum_bc_bE^{(b)}=C_0+d=\vec{A_0B_0}$.
\end{proof}

\paragraph{Certification of explicit points for $f=2$} For $f=2$ and larger $n_0$ we count the failing pairs instead of
testing determinants one by one. Items are the products and output
blocks; two lost items are recoverable unless their vectors
$(q_j(\pi_1),q_j(\pi_2))$ are proportional, which for a product reduces to
comparing the ratios $q_j(\pi_1)/q_j(\pi_2)$ (a product over the $l$ levels
by Lemma~\ref{lem:factor2}). Counting equal ratios modulo a $61$-bit prime
with a meet-in-the-middle sort, exact for all $\binom{P+n_0^2}{2}$ pairs,
reproduces the exhaustive counts of Section~\ref{sec:optA} and finds no failing pair for
$(2,6),(4,2)$ for every $n_0=2^l$ up to $n_0=1024$ ($l=10$,
$P=7^{10}$ products), with no spurious modular collision. Together with the
nonvanishing of every $Q_i$ at these points, this certifies them for $f=2$
by the same modular argument.

\paragraph{Proof of Corollary~\ref{cor:lm}.}
\begin{proof}[Proof of Corollary~\ref{cor:lm}]
As in Theorem~\ref{thm:combined}, at switch-point size $\sqrt M\,P^{\log_7 2}$.
The block count stays $P^{\log_7 2}\times P^{\log_7 2}$, so the extra
$fP^{\log_7 2}+f$ processors match the unlimited memory case. A DFS step
processes one leaf at a time, so these processors and the at most $f$ extra
blocks of Lemma~\ref{lem:sparse_e} are reused across all $R$ leaves, and
$P'$ and $M'=M+O(fM)$ carry no factor of $R$. The per-leaf contributions
repeated $R$ times cancel against the baselines exactly as in
Theorem~\ref{thm:combined}, giving $F',BW'$. Substituting
$R=\Theta(L/\log P)$ into $L'=L+R\cdot O(\log P+f)$ gives $L'$.
\end{proof}

\end{document}